\documentclass[conference,letterpaper]{IEEEtran}
\IEEEoverridecommandlockouts
\usepackage{mathptmx,balance}

\usepackage{amsmath,amssymb,booktabs,graphicx,hyperref,xcolor}
\hypersetup{hidelinks}
\title{Economic Dispatch With Coordinated Computing and Cooling Demand Response From Data Centers}

\author{
\IEEEauthorblockN{Ahmed Alfatlawi}
\IEEEauthorblockA{
Department of Electrical and Computer Engineering\\
Wayne State University\\
Detroit, Michigan, USA}
\and
\IEEEauthorblockN{Masoud H. Nazari\textsuperscript{*}}
\IEEEauthorblockA{
Department of Electrical and Computer Engineering\\
Wayne State University\\
Detroit, Michigan, USA}
\thanks{\textsuperscript{*}Corresponding author: Masoud H. Nazari.}
\thanks{Ahmed Alfatlawi acknowledges scholarship support from the Higher Committee for Education Development in Iraq (HCED).}
}

\begin{document}
\maketitle
\begin{abstract}
Data center flexibility is constrained by computing deadlines,
cooling dynamics, and recovery requirements. This paper develops
a convex, multi-period, network-constrained economic dispatch
formulation coordinating generation with delay-tolerant computing
and cooling demand. Workload conservation ensures completion of
deferred tasks, while terminal thermal constraints enforce
recovery of the facility's thermal state. A marginal valuation
condition relates load-shifting benefits to nodal electricity
prices, recovery consumption, and service costs. Reproducible
comparisons assess individual and coordinated computing and
cooling controls and identify conditions under which flexibility
provides economic value. The framework is evaluated on the
IEEE 39-bus system with a $700$~MW data center load. The data center can adjust up to $20\%$ of its demand, and
coordinated demand response reduces its operating cost by $5\%$.
\end{abstract}

\section{Introduction}
The rapid expansion of artificial intelligence, cloud computing,
and digital services is increasing electricity demand from data
centers in the United States. Lawrence Berkeley National Laboratory
estimates that U.S. data centers consumed approximately 192~TWh in
2024, accounting for 4.7\% of total U.S. electricity
consumption~\cite{Smith2026DataCenter}. 
Data centers also offer opportunities for demand response through
coordinated management of computing workloads and cooling systems. Delay-tolerant computing tasks can be deferred within their service deadlines, while cooling demand can be adjusted within allowable thermal limits. However, these resources are coupled: changing computing activity modifies heat generation and, consequently, cooling requirements. Their dispatchable flexibility therefore depends on the magnitude and duration of the requested response, workload completion requirements, and subsequent recovery \cite{Takci2025}.

These characteristics motivate an economic dispatch framework that
explicitly represents data center operational flexibility.
A large data center changes both the level and the temporal structure of electricity demand at its connection point.  Treating the entire facility as freely dispatchable is problematic: interactive services must remain available, batch jobs have deadlines, and reductions in cooling power consume finite thermal headroom. The operational question is therefore how much flexibility can be used economically while preserving the facility's required service and recovery conditions.

The economic value of a load reduction cannot be evaluated independently of its subsequent recovery \cite{Nazari2026Review}. A reduction during an expensive interval may require higher consumption during another interval, potentially creating a second congestion event. Moreover, deferring computing reduces heat production, whereas later processing increases it. Independent computing and cooling offers can consequently overstate or understate their joint feasible capability. A system operator needs an intertemporal feasible set rather than a single percentage reduction applied to every dispatch interval \cite{Biswas2026Resilience}.

Liu et al. investigate coincident-peak avoidance through workload shifting and local generation \cite{liu}. Li et al. model demand response from batch-processing internet data centers \cite{li}. Zhang et al. coordinate data centers and an aggregator, incorporating workload service characteristics and incentives \cite{zhang}. More recently, Takci et al. develop a whole-facility model combining IT scheduling, UPS operation, and cooling, and assess duration-dependent flexibility with recovery constraints \cite{takci}. These studies establish that workload flexibility, cooling coordination, and recovery-aware capability assessment already have substantial precedent. A related data-center study by the authors investigates fast demand response from data center UPS systems to damp power system oscillations and enhance stability. \cite{naps2026}.

This paper develops three technical elements: (i) a convex dispatch model that conserves computing work and restores the thermal state; (ii) a marginal valuation condition that distinguishes energy shifting from permanent curtailment; and (iii) a reproducible comparison revealing when computing and cooling controls are complementary and when flexibility has no dispatch value. 

The paper focuses on embedding computing deadlines and a coupled thermal state directly in network-constrained economic dispatch. It separates resource-cost minimization from payment settlement and provides a six-hour numerical experiment on the IEEE 39-bus system with a 700 MW data center. The experiment evaluates recovery-aware scheduling on the larger network with a disclosed line-rating reinforcement.
The remainder of this paper is organized as follows:
Section II defines the facility model. Section III embeds it in economic dispatch. Section IV derives operational implications. Section V reports the numerical experiment, and Sections VI discuss conclusions and outlines future research directions.

\section{Data Center Demand Response Model}
Let $t\in\{1,\ldots,T\}$ index intervals of duration $\Delta t$ hours, $d\in\mathcal D$ data centers, $i\in\mathcal N$ buses, $g\in\mathcal G$ generators, and $\ell\in\mathcal L$ oriented transmission lines. Power is measured in MW, energy in MWh, and thermal energy in MWh-th. Superscripts IT, C, and A denote computing, cooling, and auxiliary demand. All schedules are deterministic forecasts. Generation commitment is fixed, so startup and minimum-up/down decisions lie outside the formulation.

Data center demand is
\begin{equation}
\begin{aligned}p^{DC}_{dt}&=p^{IT}_{dt}+p^C_{dt}+p^A_{dt},\\p^{IT}_{dt}&=p^{fix}_{dt}+\kappa_d y_{dt}.\end{aligned}
\label{dc}
\end{equation}
Here $p^{fix}$ includes inflexible services and the corresponding fixed server consumption. The variable $y$ is a batch service rate in work units/hour, and $\kappa$ is MWh per work unit. This affine approximation assumes that the dispatchable operating region and available server fleet are known. Server activation, heterogeneous task energy, and nonlinear efficiency may require richer models.

\subsection{Work conservation and deadlines}
Let $a_{dt}$ be arriving work in interval $t$ and let $L_d$ be its maximum allowed delay in intervals. Assuming initially empty queues, homogeneous divisible work, and earliest-deadline-first implementation, define cumulative arrivals and service as
\begin{equation}
A_{dt}=\sum_{\tau=1}^{t}a_{d\tau},\qquad
S_{dt}=\sum_{\tau=1}^{t}y_{d\tau}\Delta t.
\end{equation}
The workload constraints are
\begin{align}
A_{d,t-L_d}\le S_{dt}\le A_{dt},\quad &0\le y_{dt}\le\overline y_{dt},\label{deadline}\\
S_{dT}&=A_{dT},\label{workend}
\end{align}
where $A_{dk}=0$ for $k\le0$. The upper bound prevents processing work before its arrival. The lower bound requires all work whose deadline has passed to be completed. Equation (\ref{workend}) prevents artificial savings from exporting unfinished jobs beyond the horizon; it is intentionally stricter for late arrivals than their external deadlines may require. A rolling-horizon application can instead carry an age-indexed queue and its obligations into the next horizon. Heterogeneous deadlines, indivisible tasks, or precedence constraints require a task- or cohort-based formulation.

A service cost can include backlog $q_{dt}=A_{dt}-S_{dt}$ and deviation from a reference service rate $y^0_{dt}$:
\begin{equation}
\Phi_d=\sum_t\left[\alpha_{dt}q_{dt}\Delta t+
\beta_{dt}|\kappa_d(y_{dt}-y^0_{dt})|\Delta t\right].
\end{equation}
These coefficients represent modeled service and scheduling costs. They must be estimated from operating data. Hard service constraints remain binding regardless of these penalties.

\subsection{Cooling and thermal recovery}
An aggregate temperature model is
\begin{equation}
\begin{aligned} C_d\frac{\theta_{d,t+1}-\theta_{dt}}{\Delta t}&=\eta_d^h p^{IT}_{dt}+h_{dt}\\&\quad-K_d(\theta_{dt}-\theta^{amb}_{dt})\\&\quad-\mathrm{COP}_{dt}p^C_{dt}.\end{aligned}
\label{thermal}
\end{equation}
$C_d$ is effective thermal capacitance in MWh-th/$^{\circ}$C; $K_d$ is conductance in MW-th/$^{\circ}$C; $h$ captures exogenous thermal gains; and $\eta^h$ converts IT electric power to heat. Ambient temperature, COP, and coefficients are parameters. Thermal and equipment limits are
\begin{align}
\underline\theta_d\le\theta_{dt}\le\overline\theta_d,\quad
\underline p^C_{dt}\le p^C_{dt}\le\overline p^C_{dt},\\
|p^C_{dt}-p^C_{d,t-1}|\le R^C_d\Delta t,\quad
\theta_{d,T+1}=\theta^{target}_d.\label{recovery}
\end{align}
The initial state is measured or estimated. Terminal recovery prohibits free use of thermal headroom. When a reference trajectory is feasible, setting its final state as the target enables fair comparisons. State-dependent COP makes the product in (\ref{thermal}) nonlinear; a calibrated piecewise-affine approximation can be used, with attention to whether discrete operating regions destroy convexity. Facility-level temperature is only a proxy for rack and chip limits and must be validated before operational use.

A feasible reference schedule defines $p^{DC,0}_{dt}$. The signed demand response is
\begin{equation}
r_{dt}=p^{DC,0}_{dt}-p^{DC}_{dt}.
\end{equation}
Positive $r$ is a reduction and negative $r$ is recovery or increased consumption. It is a reporting variable derived from physical controls. A separate free curtailment variable must not be added for the same computing or cooling capacity. Otherwise the model can count one physical resource twice. Bounds on $r$ may represent a verified contract, but they do not replace (\ref{deadline})--(\ref{recovery}).

\section{Network-Constrained Economic Dispatch}
Let $p_{gt}$ denote generator output, $w_{it}$ accepted renewable output, and $s_{it}$ unserved conventional load. The resource-cost objective is
\begin{equation}
\begin{aligned}
\min\ J={}&\sum_t\Delta t\left[\sum_g C_g(p_{gt})+\sum_i V_i s_{it}\right.\\
&\left.\quad+\sum_i c^W_{it}(\overline w_{it}-w_{it})\right]+\sum_d\Phi_d\\
&+\sum_{dt}\Delta t\,\gamma_{dt}|p^C_{dt}-p^{C,0}_{dt}|.
\end{aligned}
\label{obj}
\end{equation}
$C_g$ is convex, for example $a_gp^2+b_gp+c_g$ with $a_g\ge0$. $V_i$ is the value of lost load. The cooling penalty represents modeled control or wear costs. Compensation payments are transfers between market participants and do not belong in a social resource objective in addition to the same underlying service costs. An offer-based clearing model can instead use verified flexibility bids; its objective should then be described as offered dispatch cost rather than measured welfare.

For each bus, the lossless DC network satisfies
\begin{align}
\sum_{g\in\mathcal G_i}p_{gt}+w_{it}-D_{it}+s_{it}
-\sum_{d\in\mathcal D_i}p^{DC}_{dt}
&=\sum_{\ell}H_{i\ell}f_{\ell t},\label{balance}\\
f_{\ell t}&=b_\ell(\delta_{i(\ell),t}-\delta_{j(\ell),t}),\\
-\overline f_\ell\le f_{\ell t}&\le\overline f_\ell,\qquad\delta_{ref,t}=0,\\
\underline p_g\le p_{gt}&\le\overline p_g,\\
-R_g^-\Delta t\le p_{gt}-p_{g,t-1}&\le R_g^+\Delta t,\\
0\le w_{it}\le\overline w_{it},\qquad&0\le s_{it}\le D_{it}.
\end{align}
$H$ is the node--line incidence matrix, positive at a line's sending bus. $b_\ell$ includes the chosen base-MVA conversion so that flow is in MW. Data center service is protected through the facility constraints rather than unrestricted shedding. The model includes no renewable generation when $\overline w=0$.

With fixed equipment parameters and convex penalties, all constraints are affine and (\ref{obj}) is convex. Quadratic generation costs produce a convex quadratic program; piecewise-linear costs produce a linear program. Absolute values use standard nonnegative epigraph variables. A global optimum exists when the feasible set is nonempty and the objective is bounded below. Strict convexity is not guaranteed for every variable, so multiple optimal schedules can occur.

A centralized implementation receives feasible equipment limits and arrival forecasts, solves the dispatch, and sends computing and cooling setpoints to the facility controller. The facility must verify that aggregate schedules are realizable at job and rack level. A rolling horizon updates arrivals, temperature, renewable forecasts, and previous output each interval. Forecast uncertainty should be handled through reserve margins, scenario-based control, or robust constraints before deployment. Detailed communication protocols and privacy-preserving decomposition are beyond this implementation.

\section{Economic Interpretation}
\subsection{Marginal value of recovery-aware shifting}

Define $\lambda_{it}$ as the marginal system cost of an additional MWh of consumption at bus $i$ and time $t$, using appropriately scaled duals of (\ref{balance}). Consider a feasible infinitesimal action that reduces $\epsilon$ MWh at $(i,t)$, adds $\rho\epsilon$ MWh at $(j,s)$, and incurs incremental service cost $c\epsilon$. Its first-order change in objective is
\begin{equation}
\Delta J=\epsilon[-\lambda_{it}+\rho\lambda_{js}+c].
\end{equation}
It is locally beneficial if
\begin{equation}
\lambda_{it}>\rho\lambda_{js}+c.\label{value}
\end{equation}
For energy-neutral temporal shifting, $i=j$ and $\rho=1$. If delayed computing changes cooling demand in several intervals, the scalar recovery term is replaced by the price-weighted sum of all induced load changes. Equation (\ref{value}) is not a standalone dispatch rule: it applies only to feasible directions that respect deadlines, equipment bounds, and recovery. At an optimum, state and capacity shadow prices explain why seemingly profitable actions can remain unavailable.

Suppose the fixed-demand schedule is feasible in every comparison case, and the same nonnegative flexibility penalties vanish at that schedule. The optimum with additional optional controls cannot be more costly than the fixed-demand optimum because it can choose the fixed schedule. This is a feasible-set argument, not a guarantee of strictly positive savings. If increased controls impose mandatory activations or different terminal conditions, that ordering need not hold.

The savings from joint computing and cooling need not equal the sum of separate savings. Both controls modify the same thermal state. Computing deferral can release headroom for cooling recovery; additional cooling can permit greater later processing. Complementarity can therefore arise, but it is not a general superadditivity theorem: resource competition or saturation can instead reduce the incremental value of the second control.

Under constant COP, identical terminal thermal state, no thermal leakage, and conserved IT energy, summing (\ref{thermal}) gives conserved total cooling energy. Thus reduced dispatch cost need not imply reduced facility energy consumption. With variable COP or leakage, cooling energy can change even if work is conserved. Similarly, emissions depend on the generators displaced and added during recovery. A carbon benefit requires generator-specific emission rates or an explicit emissions constraint; economic savings alone cannot establish it.

\section{Reproducible Numerical Experiment}
\subsection{System and facility data}
\begin{figure}[ht]
\centering\includegraphics[width=\linewidth]{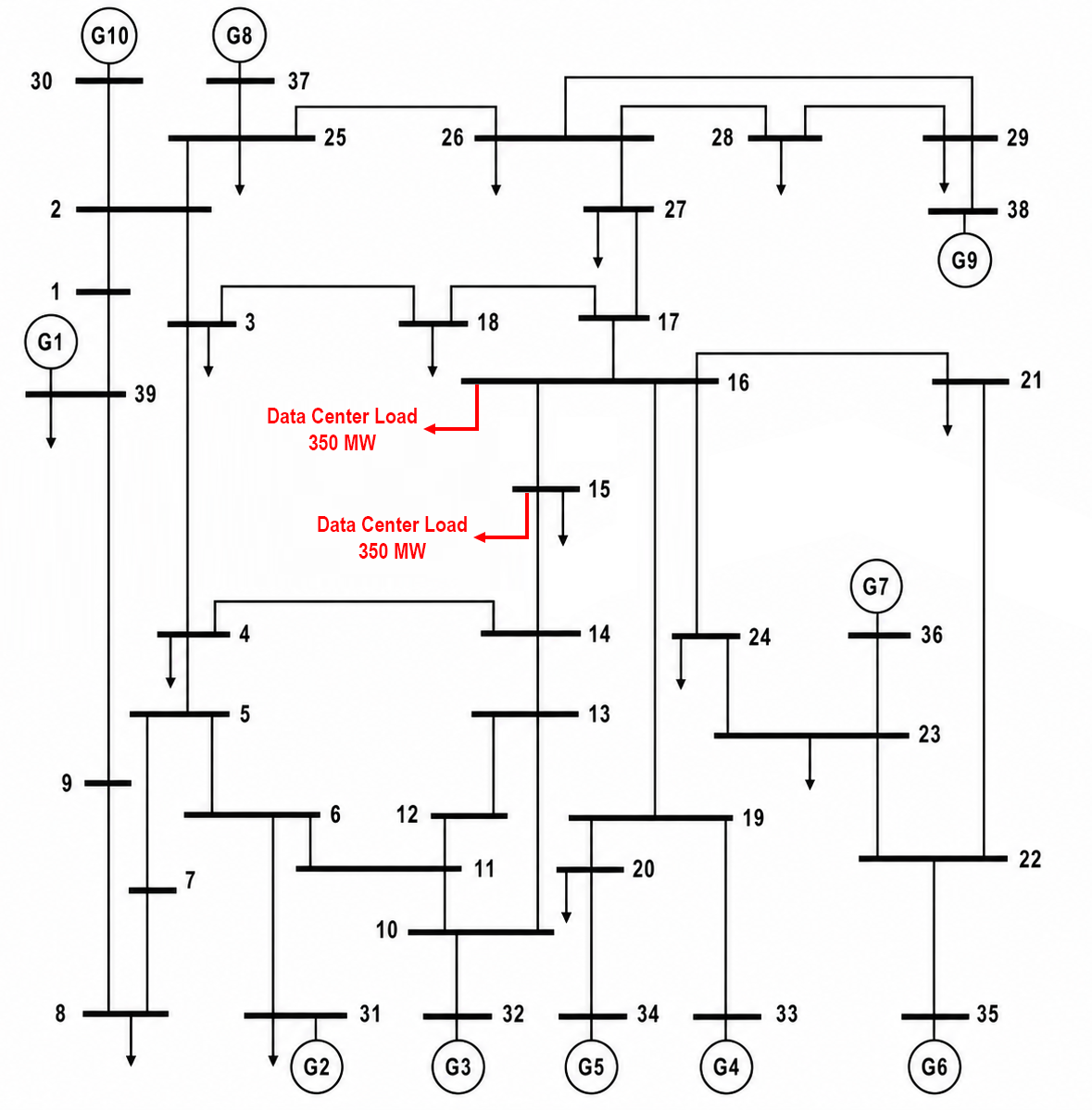}
\caption{%
Conceptual schematic of the IEEE 39-bus test-system integration, showing the two data-center connection buses. }\label{fig:Synthetic}
\end{figure}

The experiment retains the IEEE 39-bus (New England) network, which has 39 buses, 10 generators, and 46 transmission branches (Fig. \ref{fig:Synthetic}). Network data are drawn from the MATPOWER test system \cite{matpower,athay}. The source static conventional load is 6,250 MW. A total 700 MW data-center baseline demand is connected at buses 15 and 16, 350 MW at each bus, raising the static augmented load to 6,950 MW. The hourly demand response scaling factors over the six-hour horizon are:
\begin{equation}
\mathbf{m}=[0.85,\;0.90,\;0.94,\;0.98,\;0.96,\;0.88].
\label{hourlyprofile}
\end{equation}
The conventional demand at bus $i$ during hour $t$ is
$D_{it}=m_tD_i^{org}$, where $m_t$ is the hourly load
multiplier. A total baseline data center demand of $700$~MW is
equally distributed between buses 15 and 16, with
$350$~MW allocated to each bus in the nodal power
balance~\eqref{balance}. With these additional loads, the original
transmission line ratings did not support a feasible DC optimal
power flow solution in every hour. Accordingly, the rating of the
line connecting buses 2 and 3 was increased by $75$~MW to represent
a transmission upgrade associated with data center integration;
all other line ratings remained unchanged. This assumed upgrade
highlights the need to assess transmission capacity and potential
network reinforcements when planning for growing data center demand.
Generator limits and costs use the selected case data, and renewable curtailment, unserved load, and generator ramp binding are excluded from the implemented example.

\textcolor{black}{The baseline demand of the $700$~MW data center is allocated as
follows: 60\% to IT equipment ($420$~MW), 30\% to cooling
($210$~MW), 6\% to auxiliary systems ($42$~MW), and 4\% to the
uninterruptible power supply (UPS) system
($28$~MW)~\cite{naps2026}. To implement the same batch-service model as in Section II, the 420 MW IT load is separated into 327 MW fixed IT and 93 MW baseline schedulable IT. Each facility at buses 15 and 16 carries half the totals. 
The one-interval deadline, six-hour terminal work completion, $\$2$/MWh batch-deviation penalty, zero backlog penalty, and $\$1$/MWh cooling-deviation penalty follow the original illustrative numerical methodology.}

The aggregate thermal state $x_t$ in MWh-th, for constant COP = 3 and zero thermal leakage, follows the specialized form of \eqref{thermal}:

\begin{equation}
\textcolor{black}{\begin{aligned}
x_{t+1}&=x_t+(537+u_t-3p^C_t)\Delta t,\\
0&\le x_t\le126,\qquad x_1=x_7=63.
\end{aligned}}
\label{examplethermal}
\end{equation}
\textcolor{black}{Here $u_t$ is aggregate batch IT power, and the 537 MW-th constant combines 327 MW fixed IT heat and 210 MW-th exogenous heat. This is the scaled, illustrative energy-state counterpart of the original example; the two individual center states and constraints are retained in the optimization. Fixed, cooling-only, computing-only, and joint-control cases use identical arrival requirements and terminal thermal conditions. No equipment-measured thermal calibration is claimed \cite{ghatikar2012}.}

\textcolor{black}{Table~\ref{results} reports four optimized cases from the six-hour MATLAB quadratic-programming experiment; all dollar amounts refer to the complete six-hour horizon. Each case passes equality, inequality, and bound residual checks with maximum reported equality residual below $3.2\times10^{-12}$ and maximum inequality violation below $1.2\times10^{-13}$. Every case conserves exactly 4,200 MWh of data-center energy in the reported numerical tolerances.}
\begin{table}[ht]
\centering
\caption{\textcolor{black}{IEEE 39-bus six-hour dispatch outcomes (700 MW data center).}}\label{results}
\setlength{\tabcolsep}{3pt}\footnotesize
\textcolor{black}{\begin{tabular}{lrrrr}
\toprule
Case & Gen. (\$) & Flex. (\$) & Total (\$) & Save (\%)\\
\midrule
Fixed & 267000 & 0 & 267000 & 0.00\\
Cooling only & 265700 & 84 & 265800 & 0.24\\
Computing only & 265000 & 252 & 265600 & 0.28\\
Joint & 265000 & 500 & 265000 & 0.5\\
\bottomrule
\end{tabular}}
\end{table}

\textcolor{black}{Joint control reduces the objective by $\$1,330$ (0.5\%) relative to fixed demand. Cooling-only and computing-only save $\$648$ and $\$754$, respectively. In this larger-system experiment, joint savings are slightly smaller than the sum of the individual savings ($\$1,402$); thus the superadditive numerical result of the original two-bus example does not transfer to this case.}

\begin{table}[ht]
\centering
\caption{\textcolor{black}{Joint schedule: power in MW and end-of-hour thermal energy in MWh-th.}}
\setlength{\tabcolsep}{3pt}\footnotesize
\textcolor{black}{\begin{tabular}{rrrrrr}
\toprule
Hour & Batch & Cooling & Facility & Heat & $\Delta$Load\\
\midrule
1 & 93 & 230 & 720 & 0.00 & +21.00\\
2 & 93 & 210 & 700 & 0.00 & 0.00\\
3 & 93 & 210 & 700 & 0.00 & 0.00\\
4 & 7.9 & 169 & 574 & 36 & -126\\
5 & 85 & 187 & 669 & 96 & -30\\
6 & 187 & 252 & 835 & 63 & +135\\
\bottomrule
\end{tabular}}
\end{table}

\begin{figure}[ht]
\centering\includegraphics[width=\linewidth]{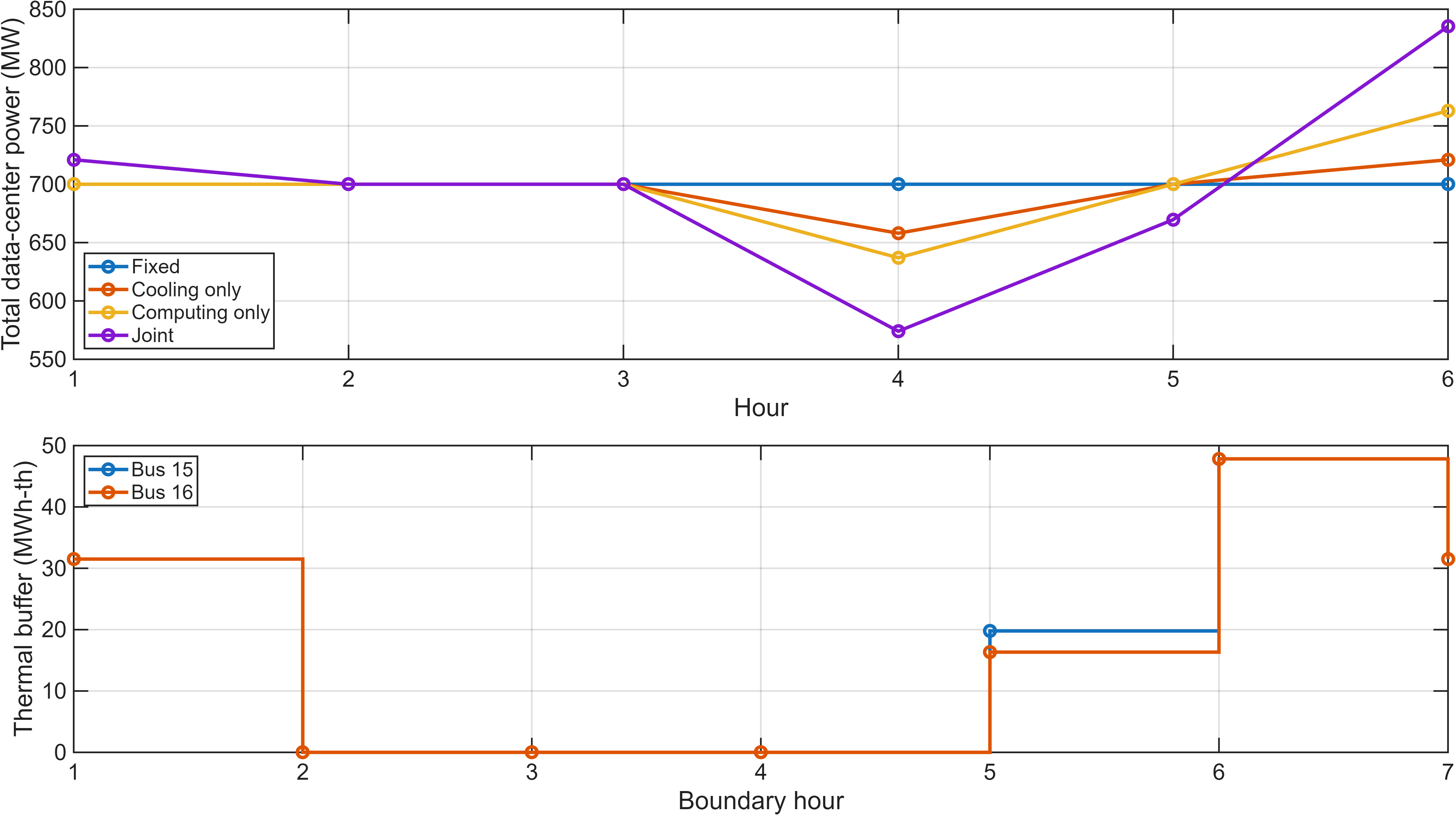}
\caption{\textcolor{black}{Optimized facility demand and joint-control thermal trajectory for the 700 MW IEEE 39-bus experiment. The Fixed curve represents operation without demand response. The Joint curve represents coordinated demand response from both computing and cooling. }}\label{fig:dispatch}
\end{figure}

\textcolor{black}{Fig.~\ref{fig:dispatch} shows facility demand and the joint-control thermal trajectory for all six hours. Joint facility load reaches 835 MW in hour 6, a 135 MW rebound relative to the fixed 700 MW baseline. The total energy remains 4,200 MWh, so the shift does not imply permanent load curtailment. At least one line constraint is binding in the joint case (maximum observed line utilization approximately 100\%). The facility model obeys the terminal thermal recovery condition with zero reported terminal-state residual.}

\subsection{Discussions and validation requirements}
\textcolor{black}{The IEEE 39-bus DC dispatch experiment establishes numerical feasibility, energy conservation, and thermal recovery for the reported reinforced-line scenario. It does not establish AC feasibility,  resilience improvement, or reliability under uncertain arrivals.} In particular, a DC model cannot evaluate voltage magnitude, reactive power, losses, or distribution feeder limits. If the data center is connected through a constrained distribution system, those constraints need a separate representation or AC validation.

\textcolor{black}{A stronger empirical follow-up should validate the present IEEE 39-bus test with documented chronological load measurements.} Comparisons should include fixed demand, cooling-only, computing-only, joint control, and an explicitly labeled idealized reduction-only upper bound. Each case should share the same work completion and terminal thermal requirements. Report objective decomposition, peak demand, line utilization, nodal prices, rebound magnitude, renewable curtailment, and solve time. Report service deadline violations and maximum temperature excursions as feasibility metrics rather than only averages.

\textcolor{black}{Future sensitivity studies should vary delay tolerance, thermal capacitance, cooling availability, bid coefficients, COP, line ratings, and generator ramps.} The thermal model should be calibrated against measured facility responses, and the resulting dispatch schedules should be validated using a higher-fidelity job scheduler and thermal simulator. Under uncertainty, dispatch performance should be evaluated using out-of-sample workload arrivals and ambient temperatures, and the cost of maintaining safety margins should be quantified. The adequacy of small reserve margins should be verified through this assessment.

The service-cost coefficients used in this paper are synthetic. Historical offers can support an offer-based dispatch interpretation, but bid data alone do not identify physical service degradation costs. Payments, baseline verification, and participation incentives require an additional market-design layer. An operator may minimize total resource cost while a data center declines participation because its private compensation is insufficient. Individual rationality and truthful bidding are separate research questions.

\section{Conclusion}
Data centers can support power system operation during peak demand through workload shifting and cooling control. Because these flexibility resources are coupled, this paper develops an economic dispatch framework that coordinates computing and cooling schedules to minimize operating costs while maintaining quality-of-service requirements. Explicit workload conservation and terminal thermal recovery constraints ensure that temporary demand reductions account for subsequent recovery consumption. By capturing the relationship between computing activity, heat generation, and cooling demand, the framework identifies feasible and economically beneficial schedules that independent optimization of these resources may overlook.

In the IEEE 39-bus case study with a $700$~MW data center load,
coordinated computing and cooling control enables demand response
of up to $20\%$ of the facility's demand. This reduces total system
operating cost by $0.5\%$ (\$1,330) relative to fixed demand and
lowers the data center's operating cost by $5\%$.  

Future research endeavor is to extend the proposed framework to account for uncertain workload arrivals, renewable generation, and ambient temperatures through stochastic or robust optimization. Calibrating the computing and thermal models using measured data and validating dispatch schedules with higher-fidelity simulators would strengthen practical applicability. 
Further research could also incorporate AC network constraints, geographically distributed data centers, and coordinated UPS storage operation. 

\end{document}